\documentclass[11pt]{article}

\usepackage{authblk}

\usepackage{epsfig}
\usepackage{amsmath}
\usepackage{amssymb}

\usepackage{hyperref}
\usepackage[utf8]{inputenc} 

\usepackage{comment}

\usepackage{geometry}
\usepackage{color}
\definecolor{darkblue}{cmyk}{1,0.3,0,0.2}
\definecolor{violet}{cmyk}{0,1,0,0.2}
\hypersetup{colorlinks, bookmarksnumbered, citecolor=darkblue, linkcolor=darkblue, pdfstartview=FitH, urlcolor=darkblue, linktocpage}

\begin{document}

\title{ \LARGE\bf 
Revisiting Quark Yukawa Couplings with Exact Magnitude Democracy
}

\author{\bf Sean Fraser}

\author{\bf Max Hyman}

\affil{\em
Physics Department, 
California State University,  
San Marcos CA 92096, USA}

\date{}
\maketitle

\begin{abstract}
In the Standard Model, quarks obtain 
mass through their Yukawa couplings
to the Higgs field, but in the weak 
basis the interaction strengths are not unique.
In the well-studied model where all
Yukawa couplings for a given type of
quark have equal magnitudes
but different phases,
we provide a complete numerical 
investigation
of the parameter space.
This is accomplished through an astute
choice of parameterization that leads
to an efficient analysis,
without relying on any specific ansatz or
approximation.

\end{abstract}

\newpage

\section{Introduction}

Despite the phenomenological success of the
Standard Model (SM) of particle physics,
one of its
outstanding problems is 
the enormous range of  
masses exhibited by the fundamental fermions
(quarks and leptons).
The physical
Yukawa couplings 
between the  
fermion mass eigenstates
and the Higgs field
span many orders of magnitude,
but this hierarchy
is not predicted from any underlying principle.
There is also
the measured phenomenon of mixing 
between differently charged
fermion mass eigenstates 
that occurs in charged weak interactions,
but again the observed pattern is not predicted within the context of the SM.

Only the Yukawa couplings for the
third generation fermions can be probed
by experiment  due to 
the extreme lightness of the 
first two generations.
One exciting idea~\cite{Branco}
is that the physical masses and mixings
in the mass basis result from
the existence of a weak interaction 
basis in which the Higgs field couples 
with equal strength (i.e. democratically) 
to all fermions
of the same charge.
In such a case, 
the weak basis Yukawa couplings
for a given fermion type are
determined by the individual phases
since the magnitudes are the same.
It is also intriguing 
that the scale of these magnitudes 
is in fact set by the physical
third generation Yukawa couplings,
precisely the ones
which are experimentally accessible.

In this work, we focus on the quark sector.
Even though the number of parameters is reduced 
compared to the SM, 
most previous studies~\cite{pert,
Ghosh,Fritzsch,
Mondragon,Xing}
have either
assumed a specific ansatz or 
examined approximate solutions 
due to the intricate nature of diagonalizing 
the mass matrices.
To our knowledge a complete numerical map of the possible solutions has not yet been performed.
That is the goal of this work.
We discuss an efficient method that separates out most of the parameters from one other, allowing us to exactly determine all possible phase patterns within the model.

This paper is organized as
follows. In Section 2 we describe 
the model and discuss the 
details of our particular choice 
of parameterization.
We then briefly consider  
in Section 3 the 
simplifying limit
in which the first two generations are 
considered massless.
Then in Section 4, we give a complete
analysis
for 
the physically correct
masses and the Cabibbo–Kobayashi–Maskawa 
(CKM) mixing matrix. In 
Section 5 we conclude.

\section{Description of the model}

In the weak interaction basis, the CKM
matrix is diagonal and
the mass terms for the 
up-type and down-type quarks
are given by
$
\overline{u'}_L H_u u'_R
$
and
$
\overline{d'}_L H_d d'_R
$
respectively. In this basis, the most general form
of the mass matrices is
\begin{equation}
H_u = \frac{\Omega_u}{3}
\left(
\begin{array}{ccc}
e^{i \phi^u_{11}} & e^{i \phi^u_{12}} & e^{i \phi^u_{13}} \\
e^{i \phi^u_{21}} & e^{i \phi^u_{22}} & e^{i \phi^u_{23}} \\
e^{i \phi^u_{31}} & e^{i \phi^u_{32}} & e^{i \phi^u_{33}} 
\end{array}
\right)
\quad , \quad
H_d = \frac{\Omega_d}{3}
\left(
\begin{array}{ccc}
e^{i \phi^d_{11}} & e^{i \phi^d_{12}} & e^{i \phi^u_{13}} \\
e^{i \phi^d_{21}} & e^{i \phi^d_{22}} & e^{i \phi^d_{23}} \\
e^{i \phi^d_{31}} & e^{i \phi^d_{32}} & e^{i \phi^d_{33}} 
\end{array}
\right)
\end{equation}
where 
$\Omega_u$ and 
$\Omega_d$ 
depend only on the physical 
quark masses
and are
determined below,
scaling as 
$\Omega_u \sim m_t$ and 
$\Omega_d \sim m_b$.
It is convenient to factor out as many phases
as possible from the mass matrices, since
only certain combinations of phases
will contribute to the physical masses
while other combinations are related to 
the CKM matrix.
The mass matrix $H_u$ can be factored as
\begin{equation}
H_u =
\left(
\begin{array}{ccc}
e^{i \eta^u_1} & 0 & 0 \\
0 & e^{i \eta^u_2} & 0 \\
0 & 0 & 1 
\end{array}
\right)
\frac{\Omega_u}{3}
\left(
\begin{array}{ccc}
e^{i A_u} & e^{i B_u} & 1 \\
e^{i Y_u} & e^{i Z_u} & 1 \\
1 & 1 & 1 
\end{array}
\right)
\left(
\begin{array}{ccc}
e^{i \zeta^u_1} & 0 & 0 \\
0 & e^{i \zeta^u_2} & 0 \\
0 & 0 & e^{i \zeta^u_3} 
\end{array}
\right)
\end{equation}
where the new parameters 
$\eta^u_j, \zeta^u_j, A_u,B_u,Y_u,Z_u$
are linear combinations of  the
$\phi^u_{jk}$.
This is a  particularly useful form
because the physical masses
only depend on 
$A_u,B_u,Y_u,Z_u$ as shown below.
We can obtain a completely analogous 
expression for $H_d$ in terms of 
$\eta^d_j, \zeta^d_j, A_d,B_d,Y_d,Z_d$:
\begin{equation}
H_d = 
\left(
\begin{array}{ccc}
e^{i \eta^d_1} & 0 & 0 \\
0 & e^{i \eta^d_2} & 0 \\
0 & 0 & 1 
\end{array}
\right)
\frac{\Omega_d}{3}
\left(
\begin{array}{ccc}
e^{i A_d} & e^{i B_d} & 1 \\
e^{i Y_d} & e^{i Z_d} & 1 \\
1 & 1 & 1 
\end{array}
\right)
\left(
\begin{array}{ccc}
e^{i \zeta^d_1} & 0 & 0 \\
0 & e^{i \zeta^d_2} & 0 \\
0 & 0 & e^{i \zeta^d_3} 
\end{array}
\right)
\end{equation}
Again, the physical masses
only depend on 
$A_d,B_d,Y_d,Z_d$.
The physical mass matrices
$M_u$ and $M_d$ are found by
rotating the quark fields
into the mass basis
so that the mass terms become
$
\overline{u}_L M_u u_R
$
and
$
\overline{d}_L M_d d_R
$, therefore

\begin{equation}
V^u_L H_u {V^u_R}^\dag = M_u
\quad , \quad 
V^d_L H_d {V^d_R}^\dag = M_d
\end{equation}
where $V^{u,d}_{L,R}$ are unitary matrices and
\begin{equation}
M_u =
\left(
\begin{array}{ccc}
m_u & 0 & 0 \\
0 & m_c & 0 \\
0 & 0 & m_t 
\end{array}
\right)
\quad , \quad
M_d=
\left(
\begin{array}{ccc}
m_d & 0 & 0 \\
0 & m_s & 0 \\
0 & 0 & m_b 
\end{array}
\right)
\end{equation}
The unitary rotations 
$V^{u,d}_{L,R}$
are determined 
by the considering the
products 
$H_u {H_u}^\dag$,
$H_d {H_d}^\dag$,
${H_u}^\dag H_u$ and  
${H_d}^\dag H_d$,
which 
are diagonalized as
\begin{eqnarray}
V^u_L H_u {H_u}^\dag {V^u_L}^\dag = M_u^2
\quad , \quad 
V^d_L H_d {H_d}^\dag {V^d_L}^\dag = M_d^2
\\
{V^u_R}^\dag {H_u}^\dag H_u V^u_R = M_u^2
\quad , \quad 
{V^d_R}^\dag {H_d}^\dag H_d V^d_R = M_d^2
\end{eqnarray}
The detailed forms of
$V^{u,d}_{L,R}$
will be described
below but will not be needed until Section 4.
The characteristic equation 
determining the eigenvalues for either
$H_u {H_u}^\dag$ or
${H_u}^\dag H_u$
leads to
the expressions
\begin{eqnarray}
\Omega_u^2 &=& m_u^2+m_c^2+m_t^2
\\
\nonumber \\
9 - \epsilon_u &=&
\cos A_u+\cos B_u +\cos Y_u +\cos Z_u  
+ \cos (A_u-B_u) + \cos(A_u-Y_u) \nonumber \\
&& + \cos (B_u-Z_u) + \cos(Y_u-Z_u) 
 + \cos(A_u-B_u-Y_u+Z_u) \\
\nonumber \\
6 - \epsilon_u +\epsilon'_u &=& 
\cos (A_u-Z_u)
+ \cos(B_u-Y_u)
+ \cos(A_u-B_u-Y_u) 
\nonumber \\
&& + \cos (B_u+Y_u-Z_u)
+ \cos(A_u-B_u+Z_u)
+ \cos(A_u-Y_u+Z_u)  
\end{eqnarray}
where
\begin{equation}
\epsilon_u = \frac{81}{2}
\frac{m_u^2 m_c^2+m_u^2 m_t^2+m_c^2 m_t^2}
{\Omega_u^4} 
\quad , \quad
\epsilon'_u = \frac{729}{2}
\frac{m_u^2 m_c^2 m_t^2}
{\Omega_u^6} 
\end{equation}
Similarly, the characteristic equation for
either
$H_d {H_d}^\dag$ or
${H_d}^\dag H_d$
leads to expressions  that are
completely analogous 
to Eq.~(8),(9),(10),(11)
with the subscript replacement
$u \rightarrow d$.
Due to the extreme lightness of the first
two generations,
the parameters in Eq.~(11) are
$\epsilon_u \sim 10^{-3}$,
$\epsilon'_u \sim 10^{-12}$,
$\epsilon_d \sim 10^{-2}$,
$\epsilon'_d \sim 10^{-7}$.
Thus from 
Eq.~(9) and (10) we expect
all of the phases
$A_u,B_u,Y_u,Z_u$ and
$A_d,B_d,Y_d,Z_d$
to be small. 
This is shown in the scatter plots
of Fig.~1 and 2,
where for 
definiteness we have used the central values of 
the quark masses
at the renormalization scale 1 TeV
in the $\overline{\rm MS}$ scheme~\cite{running}
\begin{eqnarray}
m_u = 1.07 \,\, {\rm MeV}, \quad
m_c = 541 \,\, {\rm MeV}, \quad
m_t = 149.9 \,\, {\rm GeV},
\nonumber \\
m_d = 2.35 \,\, {\rm MeV}, \quad
m_s = 46.6 \,\, {\rm MeV}, \quad
m_b = 2.437 \,\, {\rm GeV}
\end{eqnarray} 
The correlations among
$A_u,B_u,Y_u,Z_u$ and among
$A_d,B_d,Y_d,Z_d$
are not evident in the plots. 
The sparse regions in the right-hand panels
are digital artifacts since we
randomly sample $A_{u,d}, B_{u,d}$ and then
numerically determine $Y_{u,d}, Z_{u,d}$.

\begin{figure}[!hb]
\centering
\includegraphics[scale=.5]{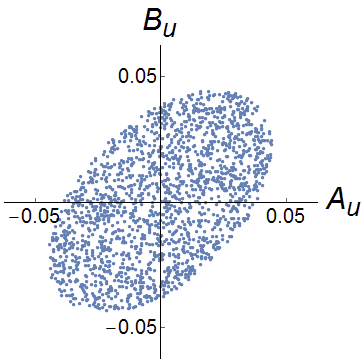}
\qquad \qquad  \qquad
\includegraphics[scale=.5]{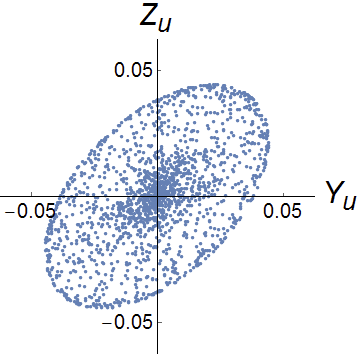}
\caption{
Scatter plots of phases (in radians)
obeying the mass conditions
for up-type quarks.
}
\end{figure} 

\begin{figure}[!hb]
\centering
\includegraphics[scale=.5]{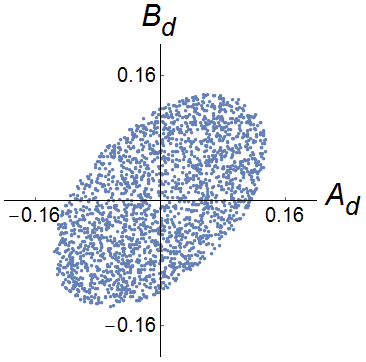}
\qquad \qquad \qquad
\includegraphics[scale=.5]{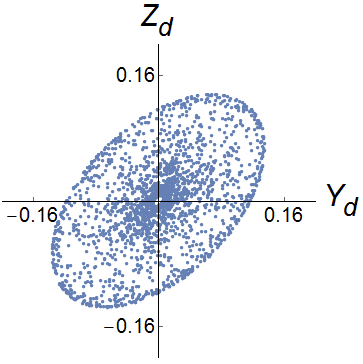}
\caption{
Scatter plots of phases (in radians)
obeying the mass conditions
for down-type quarks.
}
\end{figure} 

\newpage

The unitary rotations
$V^u_L$ and $V^d_L$ will be needed
for the CKM matrix.
They have the general forms
\begin{eqnarray}
V^u_L &=&
P^u_L
\,\,
K^u_L
\,\,
Q^u_L
\nonumber \\
V^d_L &=&
P^d_L
\,\,
K^d_L
\,\,
Q^d_L
\end{eqnarray}
where  $K^u_L$  
contains 
3 rotation angles
$\theta_1^u, \theta_2^u, \theta_3^u$ and one phase
$\delta_u$
and similarly for $K^d_L$.
The diagonal phase matrices are
\begin{eqnarray}
P^u_L &=&
{\rm diag}
(
e^{i \beta^u_1} ,
e^{i \beta^u_2} ,
e^{i \beta^u_3}
)
\\
Q^u_L &=&
{\rm diag}
(
e^{i \gamma^u_1} ,
e^{i \gamma^u_2} ,
1
)
\end{eqnarray}
with similar definitions for
$P^d_L$ and $Q^d_L$.
For each of
$K^u_L$ and $K^d_L$
there are 9 distinct possible  
parameterizations
~\cite{Rasin,repsF,reps}.
We find that only 3 of these
parameterizations possess the
extremely useful property that
is illustrated by Eq.~(16) below 
for parameterization 5 of Ref.~\cite{reps}.
Upon inspection,  
the diagonal (1,1) entries in Eq. (6)
take the remarkably simple forms
\begin{eqnarray}
\frac{\Omega_u^2}{3} &=&
m_t^2 \sin^2 \theta^u_1 +
m_c^2 \cos^2 \theta^u_1 \sin^2 \theta^u_2 +
m_u^2 \cos^2 \theta^u_1 \cos^2 \theta^u_2
\nonumber \\
\frac{\Omega_d^2}{3} &=&
m_b^2 \sin^2 \theta^d_1 +
m_s^2 \cos^2 \theta^d_1 \sin^2 \theta^d_2 +
m_d^2 \cos^2 \theta^d_1 \cos^2 \theta^d_2
\end{eqnarray}
which express
$\theta^u_1$ as a function of $\theta^u_2$
and similarly
$\theta^d_1$ as a function of $\theta^d_2$.
Using these relations, 
the other diagonal (2,2) and (3,3)
entries in Eq. (6)
express
$\theta^u_3$ as a function of $\theta^u_2$ and
$\delta_u$,
and 
similarly 
$\theta^d_3$ as a function of $\theta^d_2$ and
$\delta_d$.
The off-diagonal elements
in Eq. (6)
will be considered in the
next two Sections, along with
the CKM matrix, which 
in the mass basis 
is given by the product
\begin{equation}
V_{\rm CKM} = V^u_L {V^d_L}^\dag
\end{equation}

\section{Massless limit}

Looking back to Eq. (1),
the conditions
$m_u = m_c = 0$ and
$m_d = m_s = 0$
require that all of the phases
$\phi^u_{ij}$ be the same (up to a global phase),
and similarly for
all of the phases
$\phi^d_{ij}$.
These global phases can be absorbed into 
$u'_R$ and $d'_R$. 
We then find that
\begin{eqnarray}
\sin^2 \theta^u_1 = \sin^2 \theta^d_1 = \frac{1}{3}
\nonumber \\
\sin^2 \theta^u_2 = \sin^2 \theta^d_2 = \frac{1}{2}
\end{eqnarray}
while
$\theta^u_2$, $\delta_u$
and
$\theta^d_2$, $\delta_d$
are completely free parameters.
The CKM matrix is given by
\begin{equation}
V_{\rm CKM} =
\left(
\begin{array}{ccc}
\cos \theta^u_2 \cos \theta^d_2 +
e^{i(\delta_d-\delta_u)}
\sin \theta^u_2 \sin \theta^d_2
& 
\cos \theta^u_2 \sin \theta^d_2 -
e^{i(\delta_d-\delta_u)}
\sin \theta^u_2 \cos \theta^d_2
& 0 \\
-e^{i(\delta_d-\delta_u)}
\cos \theta^u_2 \sin \theta^d_2 +
\sin \theta^u_2 \cos \theta^d_2
&
e^{i(\delta_d-\delta_u)}
\cos \theta^u_2 \cos \theta^d_2 +
\sin \theta^u_2 \sin \theta^d_2
& 0 \\
0 & 0 & 1 
\end{array}
\right)
\end{equation}
This is a good first approximation since
the 0 entries coincide with the entries of
the physical CKM matrix whose 
corresponding elements are very small,
although due to the structure of 
the nonzero entries it only describes
one Cabibbo-like angle
without a CP-violating phase~\cite{Rasin}.
This fact has perhaps been overlooked
in the literature,
for example, 
the deduction~\cite{Fritzsch} that the massless limit automatically leads to the  
CKM matrix being the identity matrix.

\newpage

\section{Massive case}

Considering now both the diagonal
and the off-diagonal elements of
Eq.~(6) for nonzero masses, we can numerically
evaluate the parameters 
of $V^u_L$ and $V^d_L$
which satisfy the mass diagonalization
conditions.
The angles $\theta^u_1$ and $\theta^d_1$
satisfy
Eq.~(15) to a very good approximation.
Whereas
$\theta^u_2$
and
$\theta^d_2$
remain free parameters,
the values of 
$\delta_u$
and
$\delta_d$
are constrained to be small over most of the
parameter space
as shown in Fig.~3.

\begin{figure}[!h]
\centering
\includegraphics[scale=.7]{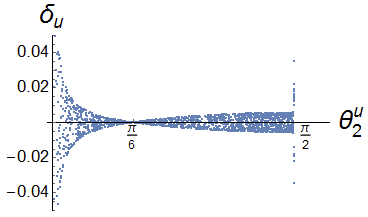}
\qquad \qquad 
\includegraphics[scale=.7]{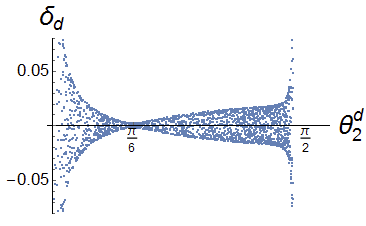}
\caption{
Plots of 
$\delta_u$
versus
$\theta^u_2$
and
$\delta_d$
versus 
$\theta^d_2$
that satisfy the mass conditions.
}
\end{figure} 

Next we can determine the values of the
rotation parameters that 
are capable of reproducing
the CKM matrix.
As above, we use the central values of 
the CKM mixing angles and CP-violating 
phase at the same renormalization 
scale~\cite{running} 
\begin{eqnarray}
\theta_{12} = 0.22704^{\circ} \quad , \quad
\theta_{23} = 0.04275^{\circ} \quad , \quad
\theta_{13} = 0.00377^{\circ} \quad , \quad
\delta_{\rm CP} = 65.26^{\circ}
\end{eqnarray}
The (3,3) element of the CKM matrix is given by
\begin{equation}
\frac{1}{3} \left(
1 + e^{i \Delta_1} + 
e^{i \Delta_2}
\right) 
\end{equation}
with
$\Delta_j= 
\eta^u_j -  \eta^d_j +
\gamma^u_j -  \gamma^d_j$ 
and
where we have assumed Eq.~(18) for 
the purpose of illustration.
This gives Fig.~4, which shows the 
values of $\Delta_1$ and $\Delta_2$ 
that reproduce the magnitude of the (3,3) element
of the CKM matrix.

\begin{figure}[!h]
\centering
\includegraphics[scale=.5]{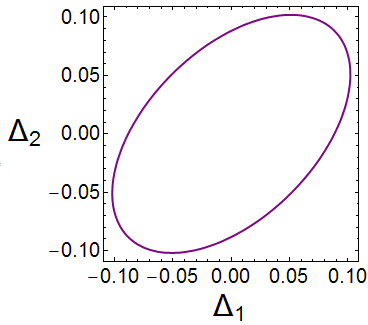}
\caption{
Values of $\Delta_1$ and $\Delta_2$ 
that reproduce the magnitude of the (3,3) element
of the CKM matrix.
}
\end{figure} 

\newpage

For an arbitrary point along the curve
in Fig.~4, we can exactly
determine the parameters 
which simultaneously reproduce the
magnitudes of the 
(1,1), (1,3), (3,1) and (3,3)
elements of the CKM matrix.
It is then a simple matter to
keep only those points which 
give the correct sign of the
Jarslkog invariant.
This results in Fig.~5.
Taking the overlap of Fig.~5 and
Fig.~3 gives the true set of 
$\delta_{u,d}$ and $\theta^{u,d}_2$
that we seek, which also
determines the precise values of 
$\theta^{u,d}_1$ and $\theta^{u,d}_3$.
For the remaining parameters,
only the combinations
$\eta^u_j -  \eta^d_j$ 
are numerically 
determined when taking into account
the mass conditions, while
the $\zeta^u_j$ and $\zeta^d_j$ 
are not constrained, and in many studies
they are simply absorbed into
$u_R$ and $d_R$. 
However, from these 9 parameters it is  then
possible to solve for the original
phases $\phi^u_{jk}$ and
$\phi^d_{jk}$ which ultimately
define the inherent structure of the model.

\begin{figure}[!h]
\centering
\includegraphics[scale=.7]{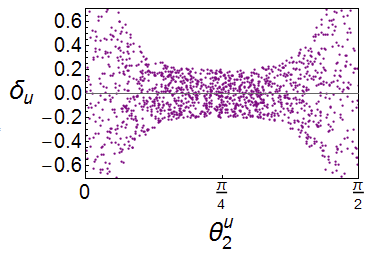}
\qquad \qquad
\includegraphics[scale=.7]{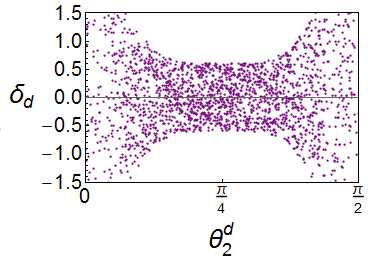}
\caption{
Plots of 
$\delta_u$
versus
$\theta^u_2$
and
$\delta_d$
versus 
$\theta^d_2$ 
that reproduce the CKM matrix.
}
\end{figure}

\section{Results and Conclusion}

We have given a complete analysis of the 
exact magnitude democratic model. 
We have identified the range of
all phases in the model using a particular 
choice of parameterization that gives a clear
picture of the parameter space.
The correlations among the
original phases in the weak basis
are difficult to convey
in a concise format, and so for brevity
we simply remark that the results we
have investigated here can serve as a check
on any particular model within this
framework that utilizes a specific ansatz.

\section*{Acknowledgements}

This work was supported in part by the McNair Scholars Program.

\newpage

\bibliographystyle{jhep} 
\bibliography{references}

\end{document}